\documentclass[aps,pra,amsmath,amssymb,amsfonts,lengthcheck,twocolumn,superscriptaddress]{revtex4-2}
\usepackage{graphicx}
\usepackage{subfigure}
\usepackage{amsmath, amsthm, amssymb, amsfonts}
\usepackage{verbatim}
\usepackage{dcolumn}
\usepackage{bm}
\usepackage{epsf}
\usepackage{color}
\usepackage[colorlinks=true,citecolor=blue,linkcolor=blue,urlcolor=blue]{hyperref}%
\usepackage{xcolor}
\usepackage{physics}
\usepackage{dsfont}
\usepackage{tikz}
\usepackage{multirow}
\usepackage{xfrac}
\usepackage{makecell}
\usepackage{algorithm}
\usepackage[noend]{algpseudocode}
\usepackage{siunitx}
\usepackage{orcidlink}

\newcommand{\id}{\mathbb{I}}

\newcommand{\bla}{bla\\bla\\bla\\bla\\bla}

\usepackage{etoolbox}

\makeatletter
\let\original@frontmatter@footnotemark\frontmatter@footnotemark
\renewcommand{\frontmatter@footnotemark}[1]{%
  \original@frontmatter@footnotemark{#1}%
  \ifnum#1=1\relax
    \textsuperscript{,\,}%
    \original@frontmatter@footnotemark{2}%
  \fi
}

\patchcmd{\doauthor}
  {\unskip\@listcomma}
  {\unskip}
  {}{\PackageWarning{authorformat}{Author comma removal failed}}

\patchcmd{\doauthor}
  {\space \@listand}
  {\textsuperscript{\@listcomma}\space \@listand}
  {}{\PackageWarning{authorformat}{Author comma placement failed}}
\makeatother

\DeclareMathAlphabet\mathbfcal{OMS}{cmsy}{b}{n}

\makeatletter
\newcommand{\currentfontsize}{\f@size pt}
\newcommand\footnoteref[1]{\protected@xdef\@thefnmark{\ref{#1}}\@footnotemark}
\makeatother

\begin{document}

\title{Unitary Reconstruction of Distant $\mathsf{CX}$s}

\author{Reece Robertson\orcidlink{0000-0003-1064-0012}}
\email{reecerobertson@umbc.edu}
\affiliation{Department of Computer Science and Electrical Engineering, University of Maryland, Baltimore County, Baltimore, MD 21250, USA}
\affiliation{Department of Physics, University of Maryland, Baltimore County, Baltimore, MD 21250, USA}
\affiliation{Quantum Science Institute, University of Maryland, Baltimore County, Baltimore, MD 21250, USA}

\author{Josey Stevens\orcidlink{0000-0003-0627-1592}}
\thanks{These authors contributed equally to this work.}
\affiliation{Department of Physics, University of Maryland, Baltimore County, Baltimore, MD 21250, USA}
\affiliation{Quantum Science Institute, University of Maryland, Baltimore County, Baltimore, MD 21250, USA}

\author{Adrian Romer \orcidlink{0009-0003-0176-1864}}
\affiliation{%
Freie Universit\"{a}t Berlin, Fachbereich Physik and Dahlem Center for Complex Quantum Systems, Arnimallee 14, 14195 Berlin, Germany
}

\author{Christiane P. Koch\orcidlink{0000-0001-6285-5766}}
\affiliation{%
Freie Universit\"{a}t Berlin, Fachbereich Physik and Dahlem Center for Complex Quantum Systems, Arnimallee 14, 14195 Berlin, Germany
}%

\author{Sebastian Deffner\orcidlink{0000-0003-0504-6932}}
\affiliation{Department of Physics, University of Maryland, Baltimore County, Baltimore, MD 21250, USA}
\affiliation{Quantum Science Institute, University of Maryland, Baltimore County, Baltimore, MD 21250, USA}
\affiliation{National Quantum Laboratory, College Park, MD 20740, USA}

\begin{abstract}
    Geometrically constrained quantum computing units exhibit a loss in fidelity when implementing circuits that necessitate two-qubit gates between qubits that are not directly connected.
    Using two recently developed methods to reconstruct the unitary part of a noisy quantum channel, this work studies the degradation of fidelity in controlled-$\mathsf{NOT}$ operations implemented on noisy, intermediate-scale superconducting quantum hardware as a function of the physical distance between the control and target qubits.
    The results show that average fidelity between the reconstructed and ideal unitaries degrades as a function of distance on two IBM Heron r2 superconducting hardware devices.
\end{abstract}

\maketitle

\section{Introduction}

The controlled-$\mathsf{NOT}$, or $\mathsf{CX}$, operation is a quintessential gate in quantum computing.
It is a member of the Clifford gate set~\cite{Gottesman1998}; it transforms superposition into entanglement~\cite{Barenco1995Conditional}; and it is sufficient for universal quantum computation when combined with single-qubit gates~\cite{Barenco1995Elementary}.
For this reason, the ability to successfully perform two-qubit gates quickly and with high accuracy is paramount to successful quantum computation.
However, on current noisy, intermediate-scale quantum (NISQ) hardware, two-qubit gates are slower and more prone to error than one-qubit operations, cf.  Tab.~\ref{tab:hardware}.

In particular, for superconducting quantum computers and other pairwise-coupled systems, the topology of the device plays a significant role at all levels of quantum information processing.
First, quantum algorithms submitted to a pairwise device must take its topology into account when compiling the algorithm \cite{Davis2020}.
Often this means that $\mathsf{SWAP}$ operations must be added into an algorithm to route quantum states that must interact through the physical qubits to a junction where the two-qubit operation can be performed \cite{Li2019, Chiew2024}.
This leads into the second point: the changes made to an algorithm to account for topology affect the ability of the quantum device to execute the algorithm effectively \cite{Liu2022}.
In particular, $\mathsf{SWAP}$ gates are among the noisiest quantum logic operations that a geometrically constrained quantum system is regularly required to perform \cite{Robertson2025Simons}.
This means that if an algorithm requires two-qubit interactions which cannot be mapped directly onto the computer's topology, then the fidelity of the algorithm will degrade.

In this paper, we probe the degradation in the fidelity of a $\mathsf{CX}$ operation on two IBM Heron r2 superconducting pairwise-connected devices as a function of the distance, or number of qubits (and hence $\mathsf{SWAP}$ gates), between the control and target qubits.
We use the method of unitary reconstruction---that is, reconstructing the unitary part of a noisy quantum channel from an ensemble of measurement results---to characterize this fidelity loss. Reconstructions are performed via two recently proposed methods that demonstrate modest tomography requirements, namely  Orthogonal Basis Reconstruction \cite{Romer2025} and Procrustes Tomography \cite{Stevens2026}. We find that as the distance between the control and target qubits of a $\mathsf{CX}$ operation increases, the proximity between the reconstructed unitary and the ideal target unitary decreases, as measured by average gate fidelity. This degradation is observed on both devices tested in this study. Interestingly, we also find that the loss in fidelity can predominantly be traced back to local errors, which can be mitigated reasonably efficiently.

This paper is organized as follows: in Sec.~\ref{sec:methods}, we provide a precise definition of the distant $\mathsf{CX}$ problem, review the two methods of unitary reconstruction used in this study as well as the average fidelity metric, and detail the hardware upon which this study is based.
In Sec.~\ref{sec:results}, we present the results of our hardware and simulation experiments that allow us to compare device simulators to noisy hardware and determine to what extent residual unitary error is nonlocal. Finally, in Sec.~\ref{sec:conclusion}, we conclude with a few remarks.

\section{Methods\label{sec:methods}}

We start by describing the problem that geometric constraints introduce, and by establishing notions, notations, and methods.

\subsection{Distant $\mathsf{CX}$ Problem}

We denote by $\mathsf{C}_d\mathsf{X}$ the controlled-$\mathsf{NOT}$ operation performed on a geometrically constrained quantum device where the control and target qubits are separated by $d$ intermediate qubits. We emphasize that in our notation a $\mathsf{C}_d\mathsf{X}$ is not a $d$-controlled $\mathsf{CX}$ operation, as described in \cite{Isenhower2011, Robertson2025Steane, Stevens_2025}, but rather a two-qubit $\mathsf{CX}$ gate where the physical qubits that initially hold the control and target states are separated by $d$ qubits. By construction, the set of qubits $\{q_i|i\in[1,d]\}$ represents an optimal path from the control and target qubits within the chip.
Moreover, letting the control qubit be $q_0$ and the target qubit be $q_{d+1}$, we have that qubit $q_i$ is adjacent to qubit $ q_{i+1}$ for all $i\in[0,d]$.
Thus, a $\mathsf{C}_d\mathsf{X}$ operation must be mediated by exactly $d$ $\mathsf{SWAP}$ operations.

\begin{figure}
    \centering
    \includegraphics[width=.65\linewidth]{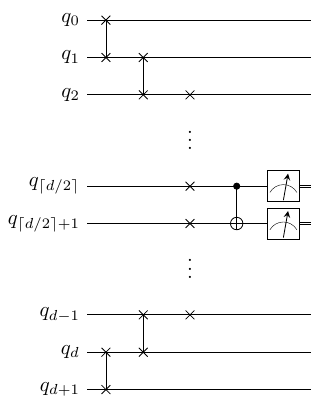}
    \caption{
        The $\mathsf{C}_d\mathsf{X}$ operation, implemented efficiently on geometrically constrained superconducting quantum hardware that supports parallel operations.
        Qubit $q_0$ holds the initial control state, and qubit $q_{d+1}$ holds the initial target state.
        The states are routed through the network by $d$ $\mathsf{SWAP}$ gates to the adjacent qubits $q_{\lceil d/2 \rceil}$ and $q_{\lceil d/2 \rceil + 1}$, where the physical $\mathsf{CX}$ is performed.
        This and all other circuit diagrams in this document were created using the $\langle \text{q}|\text{pic}\rangle$ package \cite{Draper2016}.
    }
    \label{fig:cNnot}
\end{figure}
%

Figure~\ref{fig:cNnot} shows an efficient implementation of the $\mathsf{C}_d\mathsf{X}$ operation on hardware that supports parallel operations (two or more gate operations acting simultaneously on different qubits within the chip). As we can see, at the end of the $\mathsf{C}_d\mathsf{X}$ operation, the control and target states have been relocated to adjacent physical qubits within the chip.
This is acceptable if the control and target states are measured immediately following the physical $\mathsf{CX}$ gate.

However, in algorithms where the $\mathsf{C}_d\mathsf{X}$ is a subroutine of a more complex circuit, this is often undesirable---for example, in instances where the control and target states are required to interact with the states of qubits adjacent to the physical qubits from which they originated. As an example, consider a case in which an interaction is required between the original target qubit, $q_{d+1}$, and another qubit, call it $q_{d+2}$, which is adjacent to $q_{d+1}$ and not necessarily involved in the $\mathsf{C}_d\mathsf{X}$.
In such circuits, the chain of $\mathsf{SWAP}$ gates may need to be repeated in inverse order to return the control and target states to qubits $q_0$ and $q_{d+1}$.
While it may seem natural to include the second chain of $\mathsf{SWAP}$ gates in the definition of $\mathsf{C}_d\mathsf{X}$, we refrain from doing so to avoid introducing complications which are not necessary in all cases.

\subsection{Unitary Reconstruction}

Noisy quantum channels on quantum hardware are characterized by dynamical maps $\mathcal{E}$ that encode all information about the dynamics. If one assumes that the dynamics is governed by a unitary gate (such as the $\mathsf{C}_d\mathsf{X}$) that is prone to some weak noise, then the action of the unitary part $U$ of $\mathcal{E}$ manifests itself in the preparation and measurement of input and output states, respectively. For noisy evolutions, pure input states are generally mapped to mixed outputs whose shape is determined by both the unitary part $U$ and the noise. Reconstructing $U$ requires filtering out unwanted contributions from the noise in the measurement results of the output states. This is done for a given set of input states, which can be chosen in a specific way to encode all the necessary information. Different reconstruction methods depend on the choice of these input states and the way the information of the unitary is retrieved from the output states. In the following, we briefly review two reconstruction methods~\cite{Romer2025, Stevens2026} which we will then use to reconstruct the unitary part of the quantum hardware.

The first method we consider is the orthogonal basis reconstruction (OBR) method of Ref.~\cite{Romer2025}.
This method optimizes the number of measurements to reconstruct $U$ by using a minimal orthogonal set of basis states as the input to the procedure.
Additionally, this method leverages approximate orthogonal preservation of near-unitary channels to perform reconstruction from this basis. 

The second reconstruction routine we consider constitutes a unitary projection via the Procrustes method of Ref.~\cite{Stevens2026}.
This technique reconstructs the dynamical unitary by casting the evolution of a tomographically undercomplete set of input states into a Frobenius norm minimization problem, leveraging standard state tomography to inform the method.

The key distinction between the OBR and Procrustes methods lies in a trade-off between resource efficiency and accuracy in the presence of noise: OBR offers classical resource efficiency and closed-form accessibility, whereas Procrustes tomography provides higher accuracy and stability under appreciable decoherence and sample noise. 

\subsubsection{Orthogonal Basis Reconstruction (OBR) Method}

The basic idea of the OBR method is that the task of reconstructing the unitary operation $U$ can be thought of as two subtasks---first, to identify the basis in which the unitary is diagonal and, second, to determine the eigenvalues via their phases \cite{reich2013PRA}.

The first subtask allows a degree of freedom in the input states, so long as the chosen states contain complete information. With this in mind, Ref.~\cite{Romer2025} considers two methods which utilize different inputs: the mixed state reconstruction method considers a mixed state with non-degenerate relative weights $\rho_B = \sum_k \lambda_k |k\rangle \langle k|$, whereas the pure state reconstruction employs a set of $n$ one-dimensional projectors $\rho^{(k)}_B$ in any basis of choice,
\begin{equation}
     \rho^{(k)}_B=\ket{k}\bra{k},
     \hspace{1cm} k=1,\ldots,n.
     \label{eq:rho_B}
\end{equation}
Both $\rho_B $ and $\rho^{(k)}_B$ are chosen such that they form a complete basis. In the following, we use the pure state reconstruction procedure. We choose to use pure states because they are simpler to initialize experimentally and because this procedure has a higher fidelity compared to mixed state reconstruction when the strength of the noise is high.

To complete the second subtask, that is, to identify the eigenvalues of the unitary, one considers a superposition state
\begin{equation}
    \rho_P=\sum_{j,k=1}^n \frac{1}{n} \ket{j}\bra{k}
    \label{eq:rhop}.
\end{equation}
The superposition state $\rho_P$ is rotated with respect to all of the one-dimensional projectors in Eq.~\eqref{eq:rho_B}. Since $\rho_P$ corresponds to a mutually unbiased basis state with regard to $\rho_B^{(k)}$, the relative phases of $U$ can always be reconstructed by analyzing $U\rho_B^{(k)}U^\dagger$ and $U\rho_PU^\dagger$. 

To employ the pure state reconstruction of $U$,  we also need the images of the $n+1$ initial states specified in Eqs.~\eqref{eq:rho_B}-\eqref{eq:rhop}  under the dynamical map $\mathcal{E}$ (here representing a quantum channel). 
We first discuss the exactly solvable case where the dynamical map is purely unitary, which we then generalize afterwards to the more complicated case of non-unitary dynamical maps. 
For a purely unitary dynamical map, $\mathcal{E} \equiv \mathcal{E}_U$, the image of $\rho_B^{(k)}$ is given by
\begin{equation}
    \mathcal{E}_U(\rho^{(k)}_B) = \ket{\psi_k}\bra{\psi_k},
\end{equation}
where the $\ket{\psi_k}$ form an orthonormal basis and are obtained by diagonalizing $\mathcal{E}_U(\rho^{(k)}_B)$. Furthermore, $\rho_P$ can be written as
\begin{equation}
\mathcal{E}_U(\rho_P) = \sum_{jk=1}^n \frac{1}{n} \ket{\psi_j}\bra{\psi_k}.
\label{eq:OBR_images_unit}
\end{equation}
Since the dynamics are purely unitary, pure input states are mapped to pure images. This enables the derivation of a reconstruction formula for the corresponding unitary $U$ without any further assumptions \cite{Romer2025},
\begin{equation}
U = \sum_{k}e^{i\varphi_k}\ket{\psi_k}\bra{k}.\label{eq:unitary_ansatz}
\end{equation}

On modern quantum hardware, however, noise acts as a small perturbation to the intended unitary dynamics. Thus, we now consider non-unitary dynamical maps that are sufficiently close to unitary. In this case, $\mathcal{E} \neq\mathcal{E}_U$; pure initial states are not necessarily mapped to pure image states. As a consequence, the spectral decomposition of the image $\mathcal{E}(\rho^{(k)}_B)$ cannot be expected to yield one unique basis state $\ket{\psi_k}$. However, if the dynamical map is close to unitary, then the eigenstate with the largest eigenvalue of $\mathcal{E}(\rho^{(k)}_B)$ should provide a reasonable approximation for $\ket{\psi_k}$ in Eq.~\eqref{eq:unitary_ansatz}. This approximation does not guarantee that the states $\ket{\psi_k}$ form an orthonormal basis, which is a key requirement for the OBR method, but performing a Gram-Schmidt orthonormalization on the set $\{\ket{\psi_k}\}$ resolves this issue.
Algorithm~\ref{alg:OBR} provides the corresponding pseudocode, featuring spectral decompositions (SD) and a Gram-Schmidt orthonormalization (GS).

\begin{figure}
\begin{algorithm}[H]
    \caption{Orthogonal Basis Reconstruction (OBR)}
    \begin{algorithmic}[1]
        \Require $\mathcal{E}$
        \Procedure{OBR}{$\mathcal{E}$}:
        \State $n \gets \text{dim}(\mathcal{E})$ 
            \State $\rho_P \gets \frac{1}{n} \sum_{i,j=1}^n |i\rangle\langle j|$
            \For{$i \in [1, n]$}
                \State $\rho_B^{(i)} \gets |i\rangle\langle i|$
                \State $\{(\lambda_{i,k}, |\phi_{i,k}\rangle)\} \gets \text{SD}(\mathcal{E}(\rho_B^{(i)}))$
                \State $|\tilde{\psi}_i\rangle \gets \arg\max_{|\phi_{i,k}\rangle} \lambda_{i,k}$ 
            \EndFor
            \State $\{|\psi_1\rangle, \dots, |\psi_d\rangle\} \gets \text{GS}(\{|\tilde{\psi}_1\rangle, \dots, |\tilde{\psi}_n\rangle\})$
            \State $\varphi_1 \gets 0$
            \For{$k \in [2, n]$}
                \State $\varphi_k \gets \text{arg}\left(n \langle\psi_k| \mathcal{E}(\rho_P) |\psi_1\rangle\right)$ 
            \EndFor
            \State $U \gets \sum_{k=1}^n e^{i\varphi_k} |\psi_k\rangle\langle k|$
            \State \Return $U$
        \EndProcedure
    \end{algorithmic}
    \label{alg:OBR}
\end{algorithm}
\caption{Pseudocode of the OBR reconstruction method that approximates the unitary part $U$ from a general dynamical map $\mathcal{E}$.}
\end{figure}
Finally, we briefly inspect the classical, post-processing computational complexity of Algorithm \ref{alg:OBR}. Since the diagonalization of a single output density matrix of dimension $n$ scales as $\text{O}(n^3)$ \cite{golub2013matrix},  the total diagonalization cost of $n +1$ output states is approximately $\text{O}(n^3(n+1))\approx \text{O}(n^4)$. With the cost of the Gram-Schmidt orthonormalization of a single output state of dimension $n$ being $\text{O}(n^3)$, that total cost also scales as $\text{O}(n^4)$. We conclude that the total post-processing cost of the OBR method is $\text{O}(2 n^4)\sim \text{O}(n^4)$ asymptotically. 
 
\subsubsection{Procrustes Method}

In this subsection, we describe the method of unitary reconstruction based on Procrustes process tomography.
We first introduce the \textit{Weighted Procrustes Problem},
\begin{equation}
    \min_{O}\left|\left| O A\Omega-B\Omega\right|\right|_F\,,
    \label{eq:procrustes-problem}
\end{equation}
where $A$, $B$, $\Omega$ (all given), and $O$ are all matrices such that $O A\Omega$ and $B\Omega$ have the same dimensions.
In this context, $\Omega$ is a weighting matrix applied to both $A$ and $B$.
Moreover, $||\cdot||_F$ is the Frobenius norm.
For generically complex $A$ and $B$, the solution is
\begin{equation}
    O = (B\Omega) (A\Omega)^+,
    \label{eq:procrustes-solution}
\end{equation}
where $(\cdot)^+$ denotes the Moore-Penrose pseudoinverse.  

With this problem defined, we now convert from the density operator formalism to the Fock-Liouville Hilbert space of density operators.
That is, we define
\begin{equation}
    \text{vec}(AXB) = (B^T\otimes A )\text{vec}(X),
\end{equation}
where
\begin{equation}
    \text{vec}(\cdot):\mathbb{C}^{n\times m} \rightarrow \mathbb{C}^{nm\times 1}
\end{equation}
is a vectorization operation which \textit{stacks} the columns of an $n\times m$ matrix into a vector.

Now, in a process tomography problem, we are given a collection of length-$n$ input states $\{|\psi_1\rangle,...,|\psi_N\rangle\}$ \footnote{In general, mixed-state density matrices could be provided as input; here we restrict ourselves to the case where the input states are pure.}. These are transformed by the non-unitary dynamical map, $\mathcal{E}$, such that $\rho_i = \mathcal{E}(|\psi_i\rangle\langle\psi_i|)$.
This yields the corresponding collection of density operators $\{\rho_1,...,\rho_N\}$.

Then we form $A$ such that its columns are composed of the vectorized input states, and $B$ such that its columns are the corresponding vectorized propagated states, $\text{vec}(\rho_i)$.
Moreover, $\Omega$ is a diagonal matrix whose values are given as the inverse of the fourth root of the predicted statistical variance of the $i$-th input/output state.
If $\rho_i$ is an estimation resulting from $\mathcal{N}_i$ measurement shots, $\Omega_{i,i} = \sqrt[4]{\mathcal{N}_i}$.

This gives us the $A$, $B$, and $\Omega$ matrices required for Eq.~\eqref{eq:procrustes-problem}.
With this information, we can compute the $O$ that minimizes the squared norm of errors between $A$ and $B$, which is the solution shown in Eq.~\eqref{eq:procrustes-solution}.
However, $O$ is not necessarily a unitary operation (which is required for the expected quantum gate).
Thus, we identify the closest unitary approximation, $U$, of $O$ by computing 
\begin{equation}
    \min_U\left|\left|U^*\otimes U-O\right|\right|_F.
\end{equation}
This problem is solved by utilizing the SVD of the rearrangement \cite{LOAN200085} of $O$, i.e., $\mathcal{R}(O)$, to obtain the largest (normed) Kraus operator, $K$; explicitly,
\begin{equation}
    \mathcal{R}(O) = W\Sigma V^\dagger \Rightarrow K = \frac{\sqrt{\sigma_1}}{2}\mathcal{M}\left(W_1^* + V_1^*\right).
\end{equation}
Here, $ V_1$ and $W_1$ are the vectors associated with the largest singular value, and $\mathcal{M}$ is the matrixizing operator \cite{Stevens2026}.
This Kraus operator is then projected onto the set of unitary matrices by taking the SVD of $K$, 
\begin{equation}
    K = \mathcal{W}\mathcal{S} \mathcal{V}^\dagger \Rightarrow U = \mathcal{W} \mathcal{V}^\dagger.
\end{equation}

In Algorithm \ref{alg:procrustes}, we provide a pseudocode representation of Procrustes unitary reconstruction.
Before we describe the code, however, we define several objects and functions required by the algorithm. As before, $\mathcal{E}$ represents a noisy quantum channel.
Then,
\begin{equation}
    \Psi = \{|\psi_i\rangle\in\mathbb{C}^n:i\in[1,N]\}
\end{equation}
is a set of $N$ length-$n$ pure quantum states, and
\begin{equation}
    \text{P} = \{\rho_i=\mathcal{E}(|\psi_i\rangle \langle \psi_i|):i\in[1,N]\}
\end{equation}
is the set of $N$ density matrices of size $n\times n$ corresponding to the output of the noisy quantum channel when acted on the elements of $\Psi$.
Moreover, 
\begin{equation}
    \mathcal{N} = \{\mathcal{N}_i\in\mathbb{Z}:i\in[1,N]\}
\end{equation}
denotes the set of measurement shots utilized in the estimation of $\text{P}_i$.
Finally, let $\text{SVD}(\cdot)$ be the singular value decomposition function, and let $0^{n \times n}$ be the $n \times n$ zero matrix.
\begin{figure}[ht]
    \begin{algorithm}[H]
        \caption{Procrustes Unitary Reconstruction}
        \begin{algorithmic}[1]
            \Require $\Psi, \text{P},\mathcal{N}$
            \Procedure{Procrustes}{$\Psi, \text{P},\mathcal{N}$}:
                \State $\Omega \gets 0^{N \times N}$
                \For{$i \in [1, N]$}
                    \State $\rho_i \gets \text{P}_i$
                        \State $\Omega_{i,i} \gets \sqrt[4]{\mathcal{N}_i}$
                    \EndFor
                \State $B \gets [\text{vec}(\rho_1), \dots, \text{vec}(\rho_N)]$
                \State $A \gets [\text{vec}(|\psi\rangle_1 \langle \psi|_1), \dots, \text{vec}(|\psi\rangle_N \langle \psi|_N)]$
                \State $O \gets B\Omega(A\Omega)^+$
                \State $W, \Sigma, V^\dagger \gets \text{SVD}(\mathcal{R}(O))$
                \State $K \gets \frac{\sqrt{\sigma_1}}{2}\mathcal{M}\left(W_1^* + V_1^*\right)$
                \State $\mathcal{W}, \mathcal{S}, \mathcal{V}^\dagger \gets \text{SVD}(K)$
                \State $U \gets \mathcal{W}\mathcal{V}^\dagger$
                \State \Return $U$
            \EndProcedure
        \end{algorithmic}
        \label{alg:procrustes}
    \end{algorithm}
\caption{Pseudocode of the Procrustes reconstruction method that approximates the unitary part $U$ from a general dynamical map $\mathcal{E}$.}
\end{figure}

To compare OBR with Procrustes tomography, we also assess the computational complexity of this routine. To do this, we first recall that \citet{li2019tutorialcomplexityanalysissingular} proved that the SVD of an $m\times n$ matrix can be computed with complexity $\text{O}(mn^2)$.
Additionally, in the complexity statements that follow, we assume that $n\gg N$, since for large circuits, the size of the computational space, $n$, is likely to rapidly outpace the number of circuit samples, $N$.

Evaluating the computational complexity of Algorithm \ref{alg:procrustes}, we see that the loop on lines 3-5, as well as the matrix constructions of lines 6 and 7, all have complexity $\text{O}(nN)$.
Using the standard method for matrix multiplication, computing $B\Omega$ and $A\Omega$ is $\text{O}(n^2N^2)$ \cite{li2019tutorialcomplexityanalysissingular}.
The dominant remaining cost of computing $O$ is performing the SVD required to obtain the pseudoinverse of $A\Omega$, which has complexity $\text{O}(n^4)$ by Ref.~\cite{li2019tutorialcomplexityanalysissingular}.
The complexity of computing the SVD of the $n^2\times n^2$ matrix $O$ is also $\text{O}(n^6)$, and the complexity of computing $WV^T$ is subordinate to this.
Finally, the complexity of computing the SVD of the $n\times n$ matrix $K$ is $\text{O}(n^6)$, again by Ref.~\cite{li2019tutorialcomplexityanalysissingular}.
Therefore, the complexity of this routine is $\text{O}(n^6 + n^2N^2)\sim \text{O}(n^6)$ asymptotically when $n\gg N$.

\subsection{Figure of Merit}

We use the average fidelity as a metric of merit between the reconstructed unitary $\hat{U}$ and the ideal unitary $U$.
Given a reconstructed unitary $\hat{U}$, first let
\begin{equation}
    \left\{\rho_i:i\in[1,M]\right\}
\end{equation}
be a set of $M$ pure state density matrices sampled from the Haar random distribution (in our experiments, we set $M=10^4$).
We then define the average fidelity between $\hat{U}$ and $U$ as
\begin{equation}
    \left\langle  F\left(\hat{U},U\right)\right\rangle= \frac{1}{M}\sum_{i=1}^M F\left(\hat{U}\rho_i\hat{U}^\dagger,U\rho_i U^\dagger\right),
\end{equation}
where
\begin{equation}
    F(\rho,\sigma) = \left(\text{tr}{\sqrt{\sqrt{\rho}\sigma\sqrt{\rho}}}\right)^2
\end{equation}
is the usual notion of fidelity \cite{Nielsen2010}.
When we compare the true noisy channel and unitary reconstructions, we also use the infidelity
\begin{equation}
    I(U) = 1 - \frac{1}{M}\sum_{i=1}^M F\left(\mathcal{E}(\rho_i),U\rho_i U^\dagger\right).
\end{equation}

\subsection{Hardware}\label{sec:hardware}

\begin{figure*}[ht]
    \centering
    \includegraphics[width=.65\linewidth]{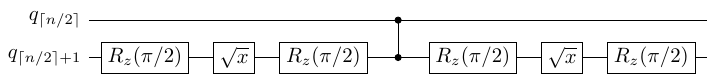}
    \caption{
        The hardware native gate representation of the $\mathsf{CX}$ operation on IBM superconducting hardware.
        It is built from $\mathsf{RZ}$, $\mathsf{CZ}$, and $\mathsf{SX}$ gates.
    }
    \label{fig:cnotDecomp}
\end{figure*}

\begin{figure}[ht]
    \centering
    \includegraphics[width=0.75\linewidth]{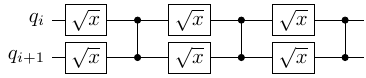}
    \caption{
        The hardware native gate representation of the $\mathsf{SWAP}$ operation on IBM superconducting hardware.
        It is built from $\mathsf{CZ}$ and $\mathsf{SX}$ gates.
    }
    \label{fig:swapDecomp}
\end{figure}

\begin{figure}[ht]
    \centering
    \includegraphics[width=0.85\linewidth]{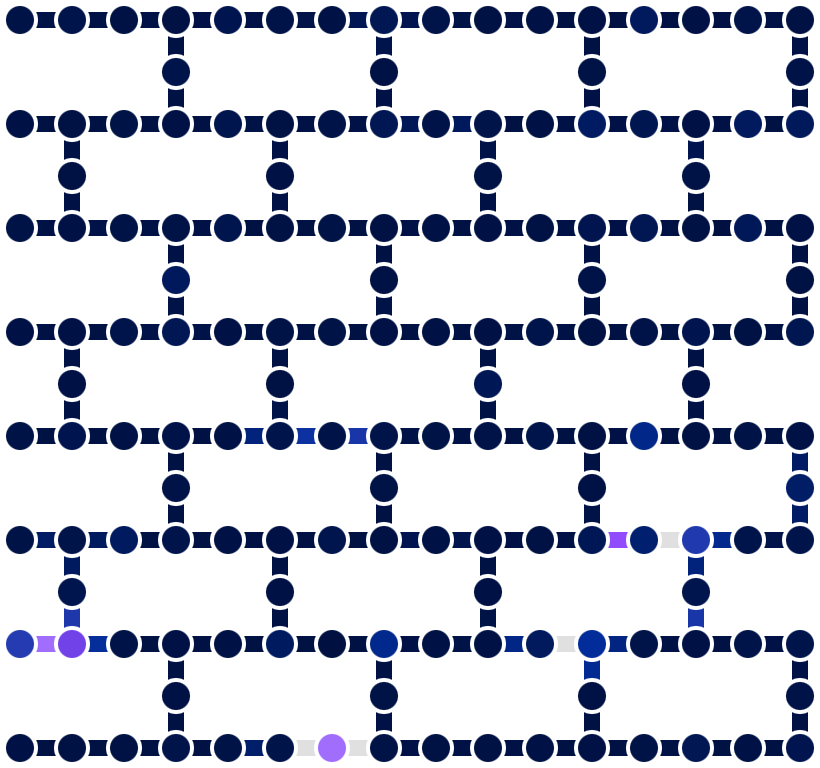}
    \caption{
        The hardware topology of the IBM Heron r2 processors (this particular image is taken from IBM Kingston at the time of job submission).
        Qubits are labeled from 0 to 155, proceeding row by row and starting in the top left corner.
    }
    \label{fig:topology}
\end{figure}

Two IBM superconducting Heron r2 quantum processors were investigated in this study: Fez and Kingston.
The native gate set for the Heron r2 processors is $\{\mathsf{CZ}, \id, \mathsf{RX}, \mathsf{RZ}, \mathsf{RZZ}, \mathsf{SX}, \mathsf{X}\}$, so the native gate expressions for $\mathsf{CX}$ and $\mathsf{SWAP}$ are given in Fig.~\ref{fig:cnotDecomp} and Fig.~\ref{fig:swapDecomp}, respectively.
Both devices contain 156 qubits arranged in a heavy-hex pattern, as shown in Fig.~\ref{fig:topology}.
Finally, the device parameters at the time of execution are given in Tab.~\ref{tab:hardware}.

\begin{table}[ht]
    \centering
    \begin{tabular}{|c|c|c|}
        \hline
        Parameter & Fez & Kingston \\
        \hline
        \hline
        T1 Time & \SI{133.9}{\micro\second} & \SI{245.7}{\micro\second} \\
        \hline
        T2 Time & \SI{100.4}{\micro\second} & \SI{164.5}{\micro\second} \\
        \hline
        1-q Gate Speed & \SI{24.0}{\nano\second} & \SI{32.0}{\nano\second} \\
        \hline
        2-q Gate Speed & \SI{68.2}{\nano\second} & \SI{68.4}{\nano\second} \\
        \hline
        Readout Speed & \SI{1560.0}{\nano\second} & \SI{2180.0}{\nano\second} \\
        \hline
        $\mathsf{CZ}$ Error & \SI{0.004342}{} & \SI{0.006796}{} \\
        \hline
        $\id$ Error & \SI{0.000385}{} & \SI{0.000435}{} \\
        \hline
        $\mathsf{RZ}$ Error & \SI{0}{} & \SI{0}{} \\
        \hline
        $\mathsf{SX}$ Error & \SI{0.000385}{} & \SI{0.000435}{} \\
        \hline
        $\mathsf{X}$ Error & \SI{0.000385}{} & \SI{0.000435}{} \\
        \hline
        Readout Error & \SI{0.019109}{} & \SI{0.019258}{} \\
        \hline
    \end{tabular}
    \caption{
        The parameters for each quantum hardware chip at the time of job submission.
        Parameters include the T1 and T2 times, gate speeds, and gate errors for the gates used in our circuits.
        All values are averaged over all qubits and connections within the chip.
    }
    \label{tab:hardware}
\end{table}

\section{Results}\label{sec:results}

\subsection{Calibration of unitary reconstruction}

\begin{figure}[b]
    \includegraphics[width=\linewidth]{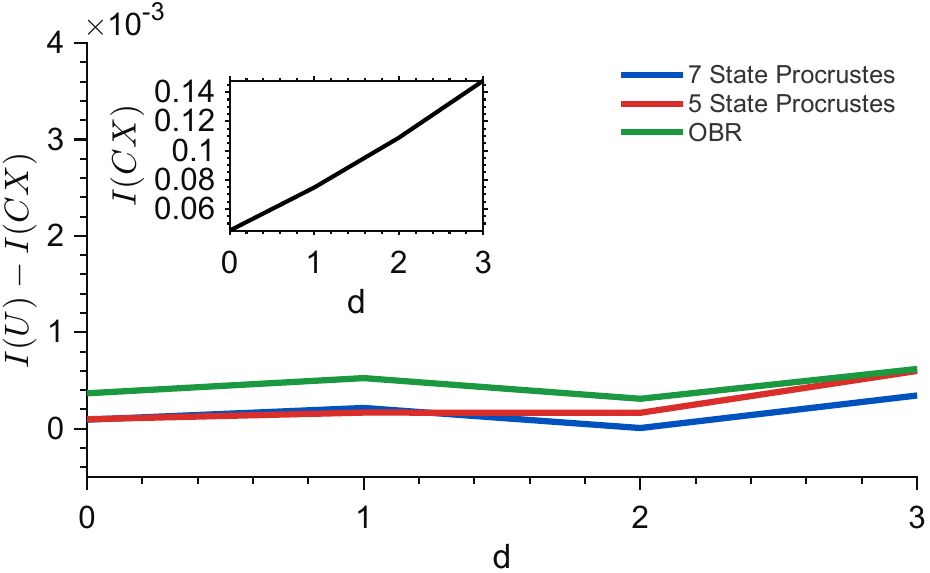}
    \caption{
        The main figure shows the relative infidelity between the reconstructed gates and an ideal $\mathsf{C}_d\mathsf{X}$ gate based on state tomography data gathered from the IBM FakeAthensV2 simulator, as compared to the infidelity of an assumed ideal $\mathsf{CX}$ gate, as a function of the distance between the target and control qubits.
        The OBR reconstruction method (green), which utilizes five pure input states $\{\ket{00},\ket{01},\ket{10},\ket{11}, \mathsf{H}^{\otimes2}\ket{00}\}$, is shown alongside the two implementations of the Procrustes unitary reconstruction method: one using the same five input states (red), and a second adding two additional input states $\{\mathsf{H}\otimes\id\ket{00},\id \otimes \mathsf{H}\ket{00}\}$ (blue). The inset shows the infidelity of the ideal $\mathsf{CX}$ gate compared to the reconstructed process as a function of the distance between target and control.}
    \label{fig:processComparison}
\end{figure}

\begin{figure*}[t]
    \centering
    \subfigure[Fez simulator\label{fig1:fez-simulator}]{%
        \includegraphics[width=0.48\linewidth]{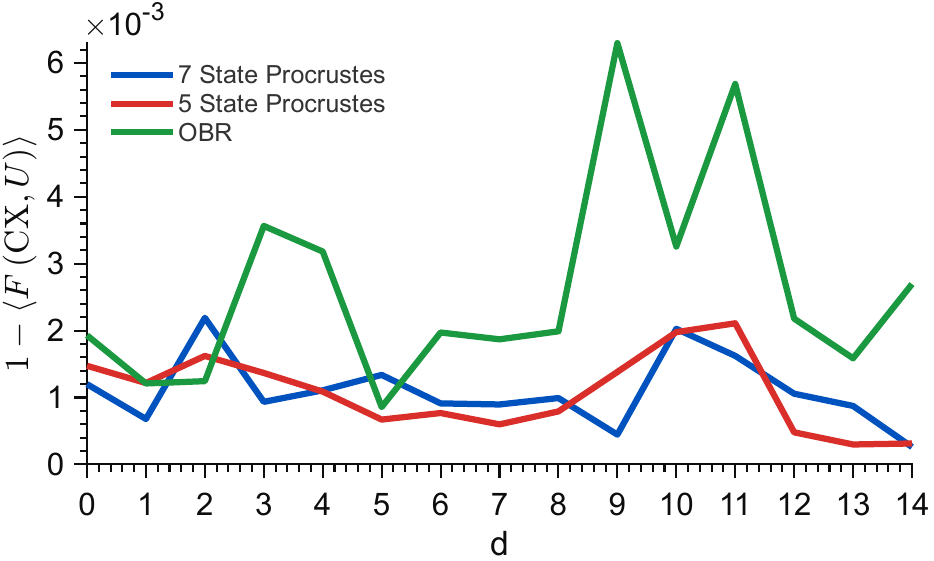}%
    }\hfill
    \subfigure[Fez hardware\label{fig1:fez-hardware}]{%
        \includegraphics[width=0.48\linewidth]{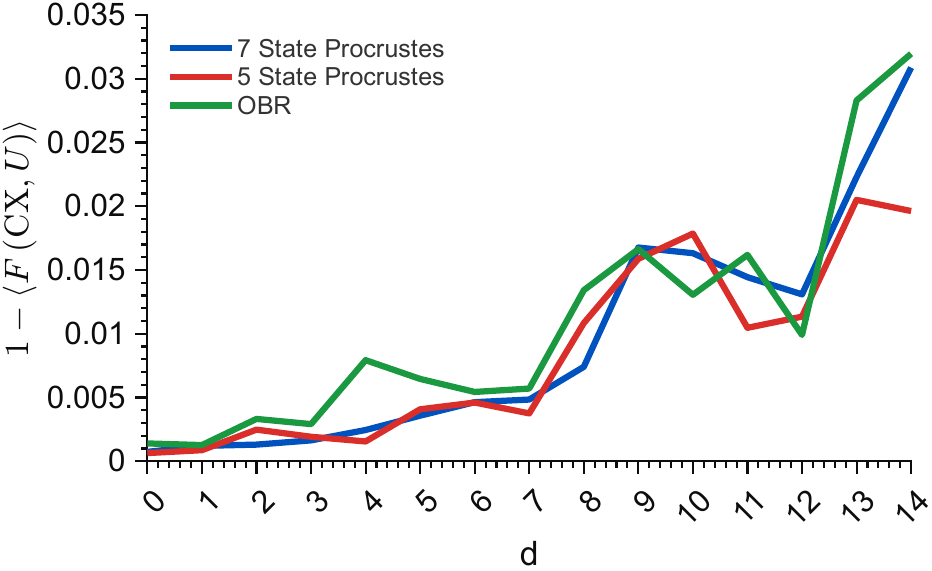}%
    }\\[0.5em]
    \subfigure[Kingston simulator\label{fig1:kingston-simulator}]{%
        \includegraphics[width=0.48\linewidth]{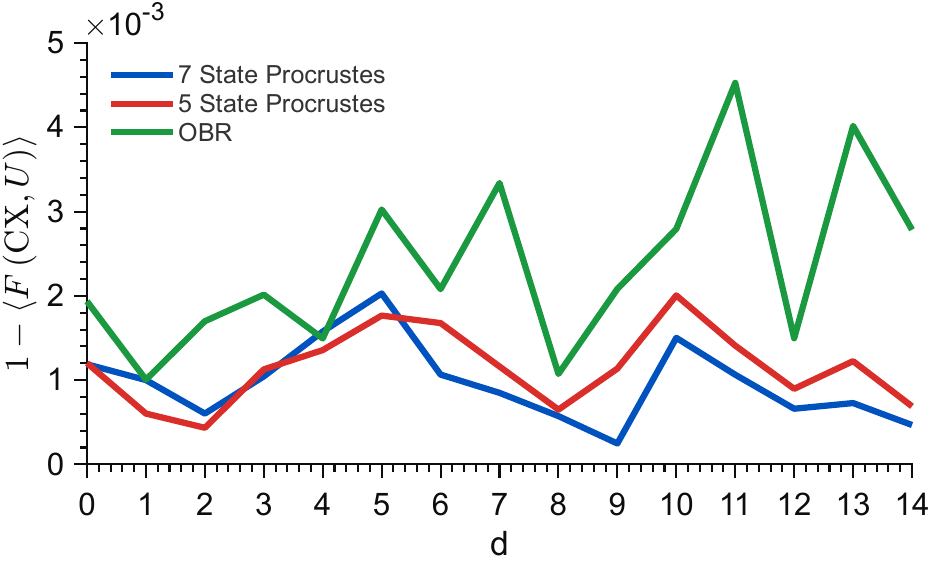}%
    }\hfill
    \subfigure[Kingston hardware\label{fig1:kingston-hardware}]{%
        \includegraphics[width=0.48\linewidth]{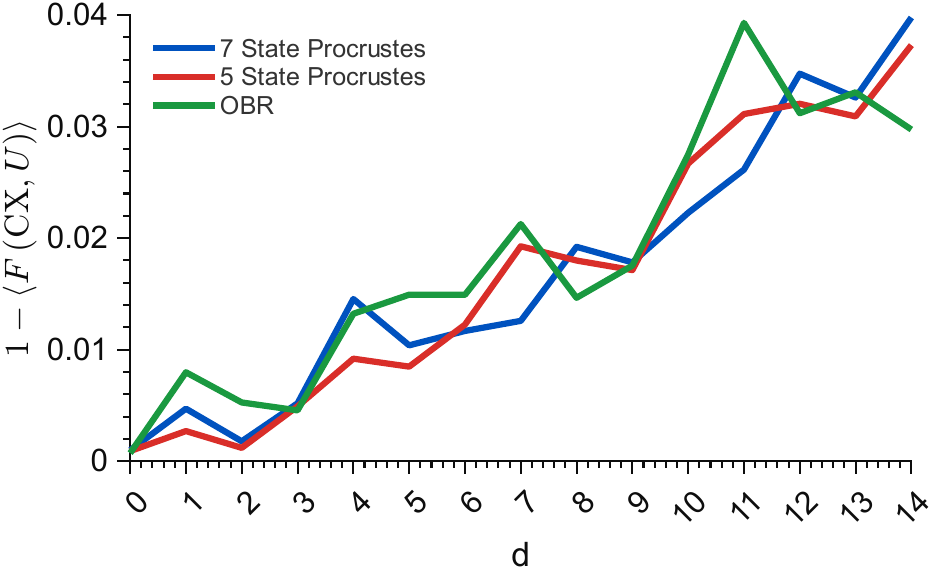}%
    }
    \caption{
        Infidelity between the reconstructed gates and an ideal $\mathsf{C}_d\mathsf{X}$ gate based on state tomography data gathered from the IBM Fez and Kingston simulators and hardware as a function of the distance between the target and control qubits. 
        The OBR reconstruction method (green), which utilizes five pure input states $\{\ket{00},\ket{01},\ket{10},\ket{11}, \mathsf{H}^{\otimes2}\ket{00}\}$, is shown alongside the two implementations of the Procrustes unitary reconstruction method: one using the same five input states (red), and a second adding two additional input states $\{\mathsf{H}\otimes\id\ket{00},\id \otimes \mathsf{H}\ket{00}\}$ (blue).
    }
    \label{fig:hardwareComparison}
\end{figure*}

To begin, we benchmark the effectiveness of both methods used for reconstruction against an implementation of full process tomography via the Choi matrix method \cite{Romer2025, Stevens2026}. We use a noisy simulator for this task, which allows us to validate our confidence in our reconstruction methods before executing jobs on real quantum hardware (where conducting full process tomography is unreasonably expensive for the current study).
We use the IBM FakeAthensV2 simulator for this effort, which approximates the noise characteristics of the retired five-qubit IBM Athens device \cite{ibm_fake_athens}.

The inset of Fig.~\ref{fig:processComparison} shows the average infidelity between the reconstructed unitary gates and the ideal $\mathsf{CX}$ gate.
These results demonstrate that the tomographically reconstructed process deviates from the ideal $\mathsf{CX}$ gate arising from non-unitary effects of the noisy gate that grow with the distance between the two qubits.
Additionally, both reconstruction methods can, in the presence of a noisy process, recover unitary gates of approximately the same infidelity with respect to the ideal gate.  
We note that Procrustes tomography tends to provide slightly more accurate reconstructions of the noisy process. This behavior is due to the fact that Procrustes reconstruction is an explicit optimization over the collected data, while OBR is an analytical solution based on the assumed orthogonality of projected states; processes that do not maintain orthogonality can result in additional error and over-respond to sample fluctuations.
The weak dependence of the infidelity between the process and the reconstructed unitary gates is rationalized in terms of depolarizing noise rather than a systematic unitary error.

\subsection{Fidelity degradation on IBM quantum hardware}

We proceed with the unitary reconstruction on the genuine superconducting devices.
For the jobs run on IBM Fez, the control qubit was selected to be qubit 140 (the far left qubit on the bottom row), and the target qubit ranged down the row from 141 to 155.
For the jobs run on IBM Kingston, the control qubit was selected to be qubit 40 (the far left qubit on the third full row), and the target qubit ranged down the row from 41 to 55.
In both cases, these rows were among the most reliable under the then-current calibration.
We set the transpiler optimization level to 0 to ensure that qubits are not relabeled during execution, and we do not use dynamic decoupling.


\begin{figure*}[ht]
    \centering
    \subfigure[Fez simulator\label{fig2:fez-simulator}]{%
        \includegraphics[width=0.48\linewidth]{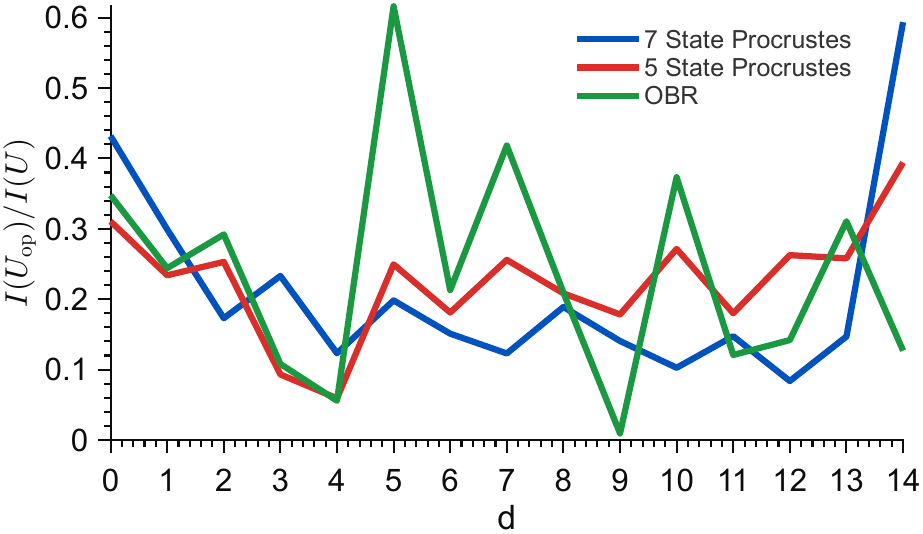}%
    }\hfill
    \subfigure[Fez hardware\label{fig2:fez-hardware}]{%
        \includegraphics[width=0.48\linewidth]{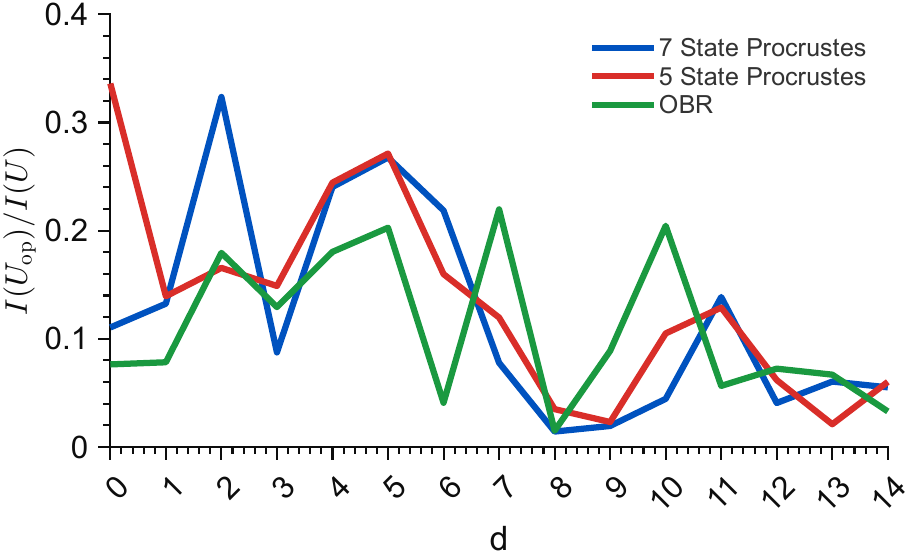}%
    }\\[0.5em]
    \subfigure[Kingston simulator\label{fig2:kingston-simulator}]{%
        \includegraphics[width=0.48\linewidth]{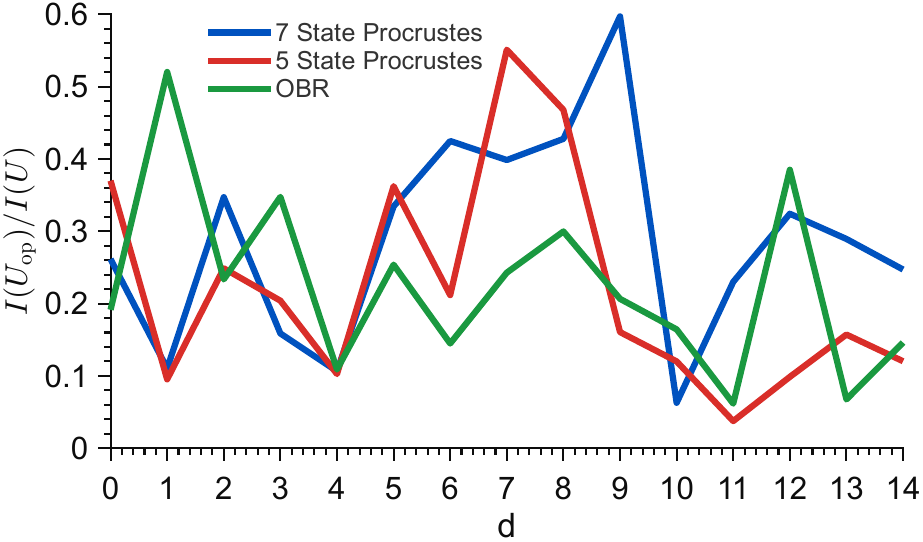}%
    }\hfill
    \subfigure[Kingston hardware\label{fig2:kingston-hardware}]{%
        \includegraphics[width=0.48\linewidth]{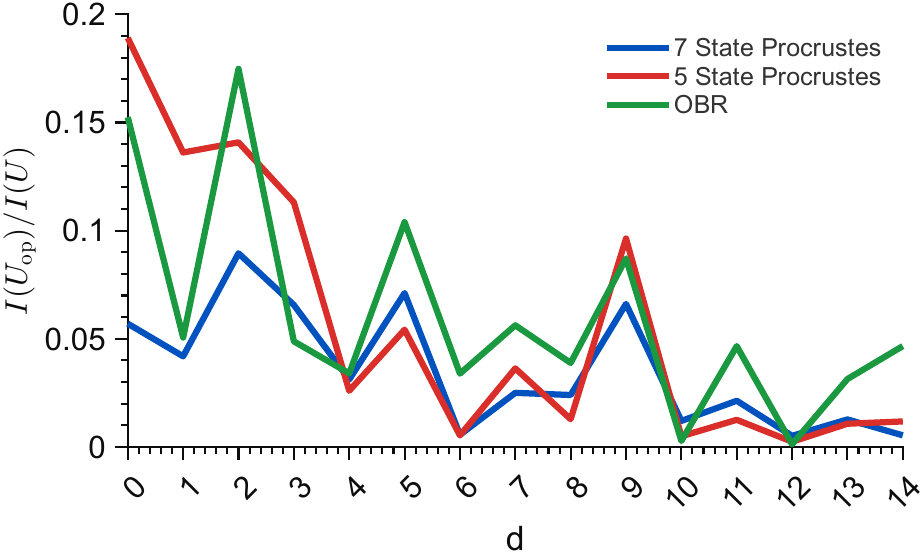}%
    }
    \caption{
        Infidelity ratios of locally optimized reconstructed gates to the reconstructed gates without local optimization.  Infidelities are calculated with respect to an ideal $\mathsf{C}_d\mathsf{X}$ gate based on state tomography data gathered from the IBM Fez and Kingston simulators and hardware as a function of the distance between the target and control qubits. 
        The OBR reconstruction method (green), which utilizes five pure input states $\{\ket{00},\ket{01},\ket{10},\ket{11}, \mathsf{H}^{\otimes2}\ket{00}\}$, is shown alongside the two implementations of the Procrustes unitary reconstruction method: one using the same five input states (red), and a second adding two additional input states $\{\mathsf{H}\otimes\id\ket{00},\id \otimes \mathsf{H}\ket{00}\}$ (blue).
    }
    \label{fig:hardwareComparison Locally Optimized}
\end{figure*}

The average fidelity, $F$, is plotted in Fig.~\ref{fig:hardwareComparison} as a function of the physical distance, measured in the number of qubits, $d$, between the initial control and target qubits of the $\mathsf{C}_d\mathsf{X}$ operation for the two hardware devices and their available noisy simulators.
From the figure, we observe that while the device simulators predict nearly no distance dependence of the infidelity between the reconstructed unitary and the ideal $\mathsf{CX}$ gate, the realized devices demonstrate a clear increasing trend.
From these results, we see that the true device noise includes residual unitary noise not accounted for in the noise models of the simulators.
Since the noise models include measured relaxation and dephasing noise and then attribute the residual noise to a calibrated depolarization channel \cite{ibm_fake_provider, ibm_build}, it seems that unitary noise may be incorrectly attributed to depolarization.  

It is also worth noting that these results do not account for qubit-site-specific readout errors which could result in per-site bias.  Such biases may exist on the device, but are not expected to follow a systematic trend.  Since hardware distance trends are significantly larger than the observed noise, we conclude that these are a real phenomenon and unlikely to be the result of site-specific errors in the experimental setup.  

\subsection{Local corrections}

Since we have identified the fact that distant gates have an increasing unitary drift from the idealized gate, a natural question is whether this drift can be corrected.
Of particular interest are local corrections via Pauli rotations that could be performed on either the control or target qubits.
The interest in local operations is twofold: first, if no restrictions are considered, the unitary portion of the gate error can be made arbitrarily small, and the results are only a statement about global device calibration.
Second, variable local rotations often have hardware-native implementations with errors orders of magnitude lower than those of their nonlocal counterparts, which frequently are not variable.

To probe the local-nonlocal nature of the unitary error, we find the closest gate, $U_\text{op}$, to $\mathsf{CX}$ that can be achieved via only local rotations of the extracted gate $U$.
To find $U_\text{op}$, we perform numerical maximization of the form 
\begin{equation}
    \max_{\vec{x}\in [0,2\pi]^{13}} \left|\langle U_\text{op}(\vec{x}),CX\rangle_{\text{HS}}\right|,
\end{equation}
where $\langle:,:\rangle_{\text{HS}}$ is the Hilbert-Schmidt inner product. 
The optimized local gate has the form 
\begin{equation}
    U_{\text{op}}(\vec{x}) = e^{ix_1} \left(U_1(\vec{x})\otimes U_2(\vec{x}) \right) U\left(U_3(\vec{x})\otimes U_4(\vec{x}) \right),
\end{equation}
where $x_i$ is the $i\text{th}$ entry of $\vec{x}$ and the local rotation operations are given by,
\begin{align}
    U_i(\vec{x}) &= \exp\left(-\frac{i}{2} \left(x_{3i+2}\sigma_x + x_{3i+3}\sigma_y + x_{3i+4}\sigma_z \right) \right),
\end{align}

Figure~\ref{fig:hardwareComparison Locally Optimized} shows how the ratio of the infidelities of the locally optimized reconstructions to the unoptimized reconstructions scales with the distance between control and target qubits.  
For the device simulators, we see no discernible trend in the infidelity ratios; however, the device hardware data demonstrates a trend that the locally optimized gates perform significantly better with increasing distance.
In general, we see that the infidelity is reduced by anywhere between $40$--$99\%$.
These results show that the unitary part of nonlocal errors could (in principle) be corrected by low-noise local gates. This could, in turn, improve the performance of algorithms which are known to be robust to depolarizing noise but which are fragile with respect to coherent errors \cite{Ding2026RobustGroundState, Dalal2023NoiseTailoring}.

\subsection{Non-local unitary errors}

After considering local corrections, we now seek to characterize the non-local deviations. This is motivated by gate compilation. Provided we know which unitary is implemented, circuits can be compiled with this gate rather than the $\textsf{CX}$.
To this end, we leverage the fact that all unitary matrices $\hat{U} \in SU(4)$ have a Cartan decomposition of the form
\begin{align}
\begin{split}
    \hat{U}    &= \hat{k}_1 \exp{\frac{i}{2} \big( c_1 \hat{\sigma}_x \otimes  \hat{\sigma}_x + c_2  \hat{\sigma}_y \otimes  \hat{\sigma}_y + c_3  \hat{\sigma}_z \otimes  \hat{\sigma}_z \big)  }  \hat{k}_2        
\end{split}
\end{align}
where $\hat{k}_1,\hat{k}_2 \in SU(2) \otimes SU(2)$ are local operations on qubit $1,2$ and $c_1,c_2,c_3 \in [0,\pi]$ \cite{PhysRevA.67.042313, Chen2024}.  
The Cartan decomposition allows one to factorize two-qubit operations into local and purely non-local terms. 
The set of non-local operations forms a compact geometric domain called the \emph{Weyl Chamber} \cite{PhysRevA.67.042313}.
While multiple unitary operations each map onto the same non-local vector, $\vec{c}$, common non-local gates often lie at the extreme boundaries that are distinct in this space \cite{PhysRevA.91.062306, PhysRevA.91.062307}.

\begin{figure}[t]
\centering
 \subfigure{%
        \includegraphics[width=1\linewidth]{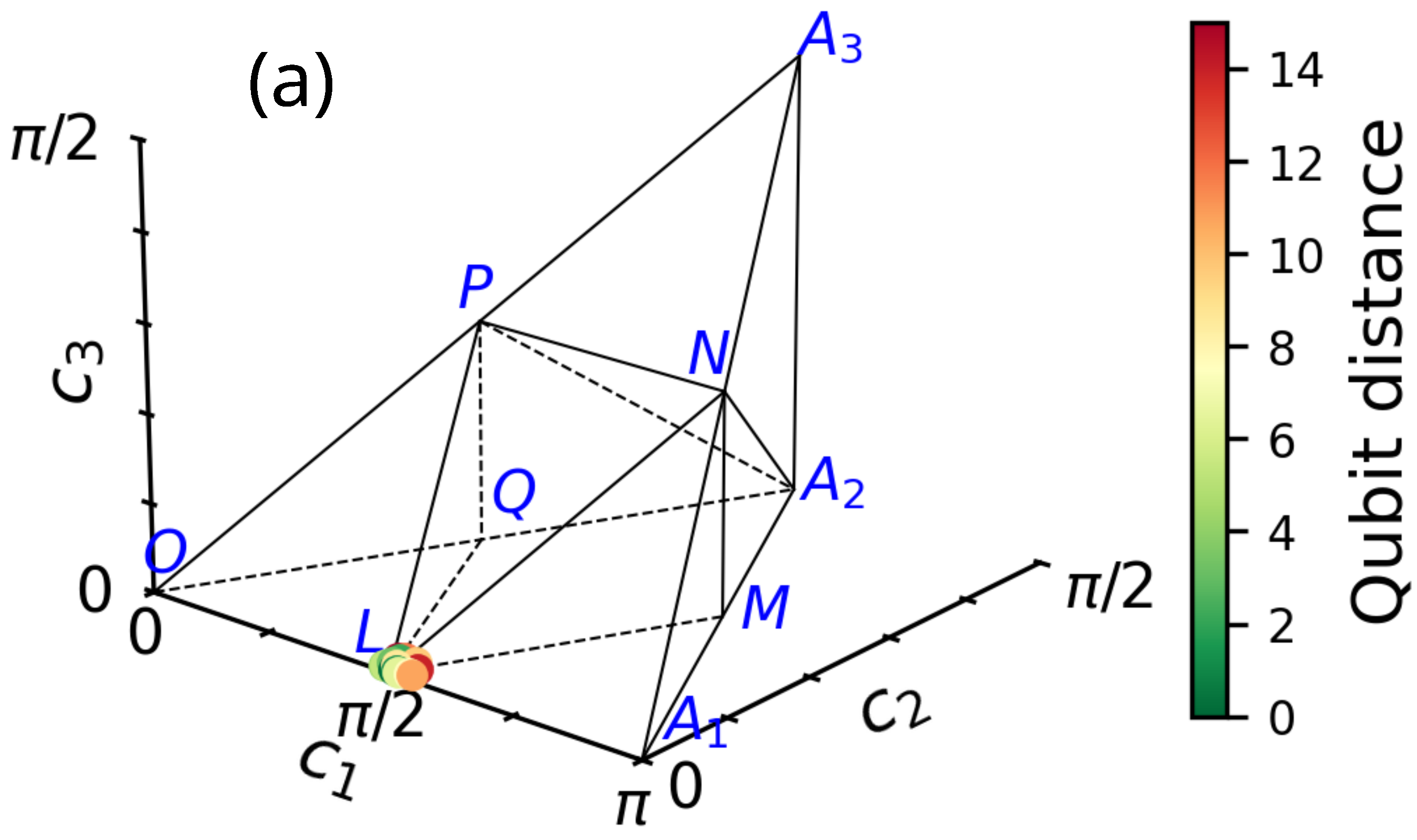}%
    }\\
    \vspace{-0.3cm}
\subfigure{%
        \includegraphics[width=0.3\linewidth]{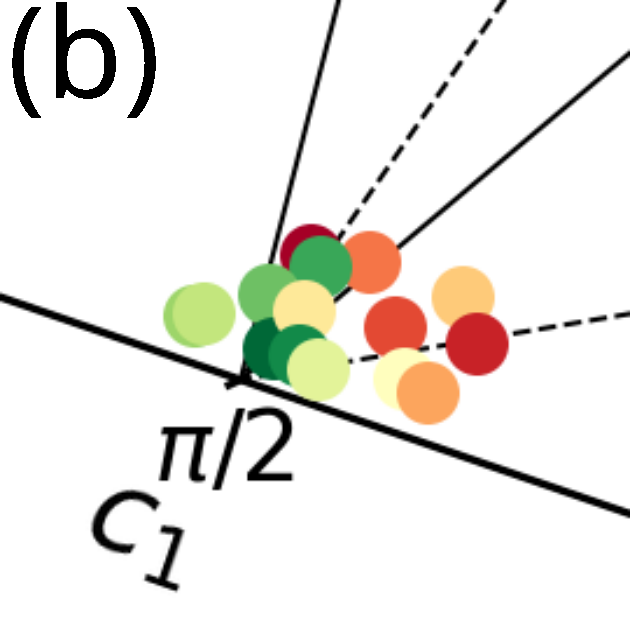}%
    }\hfill 
\subfigure{%
        \includegraphics[width=0.3\linewidth]{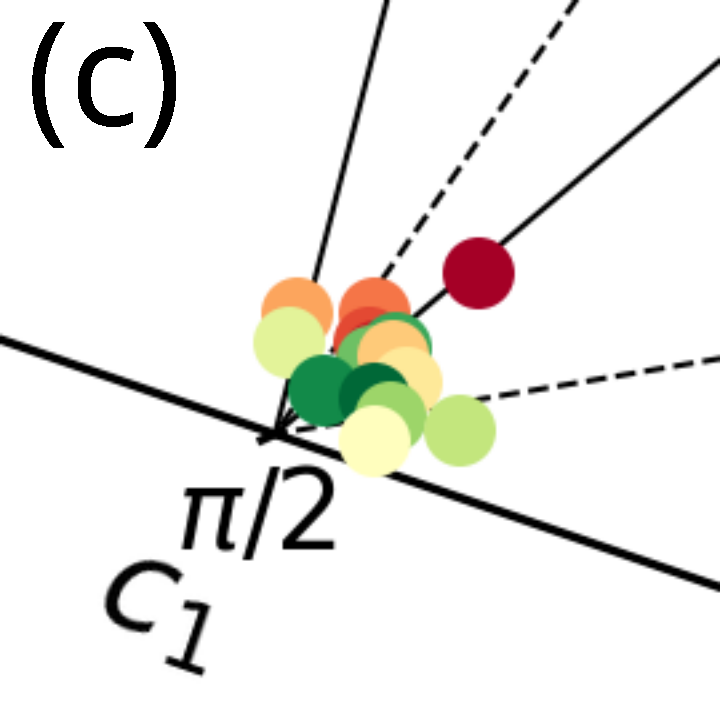}
    }\hfill
\subfigure{%
        \includegraphics[width=0.3\linewidth]{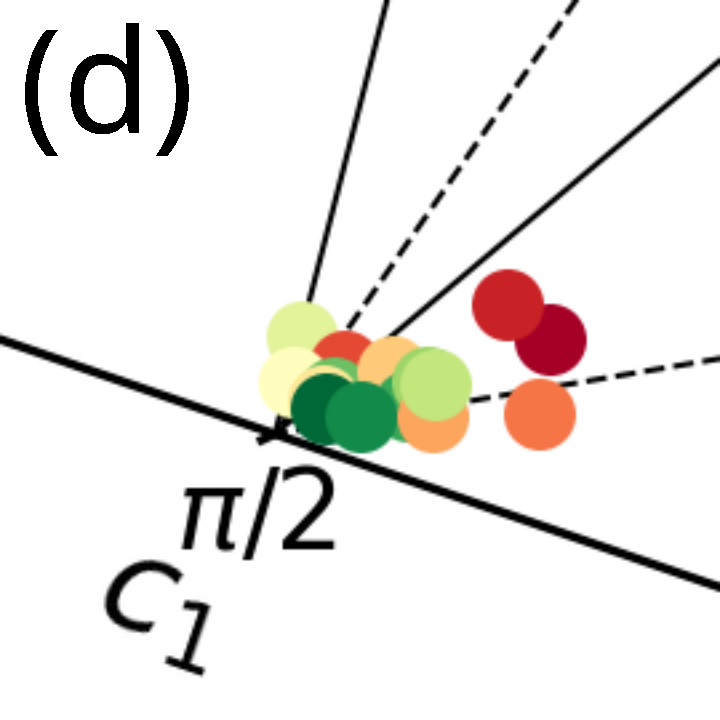}
        }%
\caption{Weyl chamber coordinates $c_i$ of the unitaries $U_d$ (where $d \in \{0,\dots,14\}$) reconstructed from the data obtained from the IBM Fez device.
Weyl chambers are shown for the OBR method in (a,b), and for the Procrustes five- and seven-state methods in (c) and (d), respectively.
The figures in (b,c,d) show an enlarged view of the $\mathsf{CX}$ region (point \textit{L}) of the Weyl chamber.}
\label{fig:weyl}
\end{figure}

Figure~\ref{fig:weyl} plots the Weyl chamber representation of the reconstructed unitary operations of distant $\mathsf{CX}$ gates as the distance increases.
While in the previous section we observed that the non-local portion of the gate error increases for increasing control-target distance, by tracking the Weyl coordinates we do not see that this error results in a systematic drift away from the $\mathsf{CX}$ point to any other location in the chamber.
Instead, there appears to be no discernible pattern to the nature of the non-local error with increasing target-control distance; unfortunately, this precludes the correction of the systematic unitary error by commonly available parametric gates. 

\section{Concluding Remarks}\label{sec:conclusion}

We investigated the implementation of $\mathsf{CX}$ gates on two geometrically constrained IBM Heron r2 superconducting NISQ devices. To this end, 
we considered $\mathsf{C}_d\mathsf{X}$ gates, which are $\mathsf{CX}$ gates where the initial control and target states reside on physical qubits separated by $d$ other qubits within the chip topology.
We executed $\mathsf{C}_d\mathsf{X}$ circuits on two superconducting hardware devices of the same generation and reconstructed the unitary part of the resultant noisy quantum channels using two different unitary reconstruction methods.
We then computed the average fidelity between our reconstructed unitaries and the ideal, noiseless unitaries.

We found that for both superconducting hardware devices, the average fidelity of the unitary portion of the gate systematically tended downward as a function of distance, falling as low as $96\%$ even after decoherence effects were removed via unitary reconstruction.
This is of high significance to quantum algorithm developers, who need to anticipate this loss of fidelity when either designing or transpiling algorithms for superconducting quantum computers.
Moreover, this effect will be compounded beyond what was observed here in algorithms that require the control and target states to be returned to their qubits of origin before proceeding with the algorithm.  

By performing optimizations over local corrections of the reconstructed gates, we observe that the hardware devices produce gates for which the error is primarily local and hence (in theory) correctable via local operations.
However, there is little systematic trend to these local errors as a function of distance, so correcting these errors via local operations will be difficult in general.
Moreover, these local errors are not well reflected in the noisy simulators, whose device characterizations rely on randomized benchmarking and over-allocate errors to depolarizing channels.
Nonlocal errors in the reconstructed gates were analyzed via Weyl chamber decompositions; this analysis again showed little systematic trend in this type of error. 
These results suggest that efficient unitary reconstruction may be useful for developing improvements in device characterization, simulation, and transpilation (for instance, by more accurately allocating coherent and depolarizing noise).

Our work also directly compared Procrustes reconstruction with the OBR method.
We found that Procrustes reconstruction offers improved accuracy, while OBR has lower post-processing computational requirements (which are unlikely to dominate the complexity of the routine when executed on NISQ devices).

The present study could be extended in several directions.
First, our reconstruction methods yield a unitary approximation of a noisy quantum process, implying that what remains beyond the approximation is due to noise processes. 
Comparison between the hardware simulators and hardware data collected reveals significant qualitative and quantitative differences given their restricted noise modeling---it may be interesting to use these unitary reconstructions to refine an existing noise model, and thus improve the usefulness of digital twins.

Second, we have so far exclusively considered superconducting quantum hardware, where chip topology is literally built into the design of the device.
Other gate-based quantum paradigms, such as trapped-ion computers, claim an all-to-all topology (for a recent example, see Ref.~\cite{Ransford2026}).
Our techniques can be used to carefully validate these claims---in particular, ionic all-to-all topology is mediated by a quantum bus (the normal modes of the ion trap), which could lead to fidelity degradation. One could explore degradation in average fidelity both as a function of chain size and as a function of the physical distance between two qubits within a linear ion chain.
However, the low-level access required to perform such an investigation is largely inaccessible to members of the quantum community outside of the companies that vend such hardware.
Even when native gate circuits are supported, the ability to specify precise physical qubits within a chain is limited (see, for example, Ref.~\cite{IonQ2026}).
Thus, while this study is highly desirable, it will require a change in public access models for state-of-the-art trapped-ion devices.

\acknowledgments{S.D. acknowledges support from the John Templeton Foundation under Grant No. 63626. Financial support from the Deutsche Forschungsgemeinschaft (DFG), Project No. 277101999, Collaborative Research Centre TRR183
(project B02) is gratefully acknowledged.}

\section*{Data Availability Statement}

All data and code for this project are open source and available at \url{https://github.com/reecejrobertson/UnitaryReconstruction}.

\section*{AI Usage Statement}

The authors did not use generative AI in this work.

\bibliography{bib}

\end{document}